\documentclass[runningheads]{llncs}
\usepackage{amsmath,amssymb,amsfonts}
\usepackage{graphicx}
\usepackage{algorithmic}
\usepackage[ruled,vlined]{algorithm2e}
\usepackage{enumitem}
\usepackage{textcomp}
\usepackage{xcolor}
\usepackage{array}
\usepackage{fancyhdr}

\usepackage{tikz}  
\usetikzlibrary{shapes}
\usepackage{pifont}
\usepackage[caption=false,font=normalsize,labelfont=sf,textfont=sf]{subfig}
\usepackage{stfloats}
\usepackage{verbatim}

\usepackage{bbding}

\usepackage[hypertexnames=false]{hyperref}

\usepackage{cite}
\usepackage[operators,sets,keys]{cryptocode}
\usepackage{multirow}
\usepackage{bm}
\usepackage{colortbl}
\definecolor{mygray}{gray}{.91}
\usepackage{booktabs}
\usepackage{threeparttable}
\usepackage{orcidlink}
\usepackage[title]{appendix}

\usepackage[utf8]{inputenc}
\usepackage[most]{tcolorbox}
\begin{document}
\title{FlexShark: Maliciously Secure Mixed-Bitwidth Transformer Inference with Efficient Modulus Conversion}
\titlerunning{FlexShark: Maliciously Secure Mixed-Bitwidth Transformer Inference}
%

\author{Yansong Zhang\inst{1,2,3} \and
Xiaojun Chen\inst{1,2,3}\and
Tingyu Fan\inst{1,2,3}\and
Qinghui Zhang\inst{1,2,3} \and
Xudong Chen\inst{1,2} \and
Ye Dong\inst{4}}

\institute{Institute of Information Engineering, Chinese Academy of Sciences, China \and
State Key Laboratory of Cyberspace Security Defense, China \and
School of Cyber Security, University of Chinese Academy of Sciences, China \\
\email{\{zhangyansong,chenxiaojun,fantingyu,zhangqinghui,chenxudong\}@iie.ac.cn} \and
National University of Singapore, Singapore \\
\email{dongye@nus.edu.sg} \\
\noindent Corresponding author: Xiaojun Chen, Email address: chenxiaojun@iie.ac.cn
}

\authorrunning{Zhang et al.}
%
%
\maketitle              
\begin{abstract}
The widespread deployment of Transformer-based inference services has raised serious privacy concerns about proprietary models and user data. Secure two-party computation (2PC) offers a cryptographic solution by allowing two parties to collaboratively perform inference without revealing their inputs. However, securely evaluating transformer models incurs substantial overhead, particularly for complex nonlinear operators whose cost grows with the computation bitwidth. Although mixed-bitwidth computation effectively alleviates this overhead in the semi-honest setting, this paradigm cannot be directly adopted in the maliciously secure setting due to the lack of efficient authenticated modulus conversion. In response to these challenges, we introduce FlexShark, a maliciously secure 2PC framework supporting efficient mixed-bitwidth transformer inference. We first propose novel authenticated modulus conversion protocols that carefully decompose modulus conversion into truncation operations through authentication-preserving primitives. We further develop an operator fusion framework that seamlessly absorbs modulus conversion into existing computation, eliminating nearly all conversion overhead in mixed-bitwidth execution. Experimental results show that FlexShark achieves up to $4.57\times$ faster preprocessing generation, $2.21\times$ lower nonlinear operator latency, $1.48\times$ lower end-to-end latency, and $1.29\times$ lower communication cost compared with the state-of-the-art Shark (S\&P'25).

\keywords{Secure multi-party computation \and Transformer inference  \and Privacy-preserving \and Mixed bitwidths \and Malicious security.}
\end{abstract}

\section{Introduction}\label{sec:intro}
Machine learning (ML), particularly large transformer models such as BERT~\cite{bert}, GPT~\cite{gpt2}, and DeepSeek~\cite{deepseek}, has driven the widespread deployment of cloud-based inference services (e.g., ChatGPT). However, this deployment paradigm raises significant privacy concerns, as users must upload potentially sensitive data to remote servers, exposing them to the risk of data leakage and misuse.

Secure two-party computation (2PC)~\cite{yao1986generate}, a fundamental setting of secure multi-party computation (MPC)~\cite{yao1982protocols}, provides a cryptographic solution to this problem by enabling two parties to collaboratively evaluate a function without revealing their private inputs. In the context of private ML inference, the model owner holds the proprietary model, while the client provides the private input, and only the inference result is revealed. Motivated by this application, a large body of work~\cite{mohassel2017secureml, DEFK+19, cryptflow2, mishra2020delphi, knott2021crypten, watson2022piranha, huang2022cheetah, pika, mdml24, mdsonic25, hao2022iron, mpcformer, gupta2023sigma, shaft, shark} has substantially improved the efficiency of secure ML inference. 
Despite this progress, securely evaluating large transformer models remains prohibitively expensive. A major source of overhead is the extensive execution of complex nonlinear functions, such as GELU, Softmax, and LayerNorm, which typically rely on costly private comparison primitives with high communication complexity increasing with the input bitwidth and multiple interaction rounds \cite{bumblebee, bolt, dong2025m, shark}. For instance, the state-of-the-art framework Shark~\cite{shark} spends approximately $74\%$ of its total runtime evaluating nonlinear operators during BERT inference.

A promising approach to mitigating this bottleneck is \emph{mixed-bitwidth computation}. Previous studies~\cite{rathee2021sirnn, wu2024ditto, dong2025m} observe that intermediate values in neural networks typically exhibit substantially smaller numerical bounds than their computational domains. Accordingly, recent works~\cite{bumblebee, bolt} assign different bitwidths to different operators, e.g., using a 64-bit ring for linear layers while executing nonlinear operators under a smaller 48-bit ring, thereby substantially reducing the cost of bitwidth-dependent nonlinear protocols. Such mixed-bitwidth execution, however, requires efficient conversion of secret values between different moduli.

Existing efficient mixed-bitwidth designs primarily focus on the \emph{semi-honest} setting~\cite{wu2024ditto, mosformer, dong2025m}, where parties follow the prescribed protocol but may attempt to infer additional information from their views. Nevertheless, real-world scenarios sometimes require protection against a \emph{malicious} adversary that may deviate arbitrarily from the protocol, e.g., by sending malformed or inconsistent messages. Maliciously secure 2PC frameworks typically achieve this stronger guarantee through authenticated secret sharing~\cite{DPSZ12, spdz2k}, where additive secret sharing ensures privacy and message authentication codes (MACs) guarantee the integrity of shared values. This additional MAC authentication, however, makes mixed-bitwidth computation considerably more challenging. Hence, existing maliciously secure 2PC inference frameworks execute the entire model under a single uniform modulus and cannot directly benefit from mixed-bitwidth optimization \cite{DEFK+19, mdml24, mdsonic25, shark}.

The key obstacle is the absence of efficient \emph{authenticated modulus conversion} primitives. Existing modulus conversion protocols are either inefficient or incompatible with authenticated secret sharing: Early approaches~\cite{rathee2021sirnn} rely on private comparison protocols, whose substantial overhead makes them impractical. Kikuchi et al.~\cite{kikuchi2018efficient} eliminate private comparison by operating over two odd moduli. However, this design forgoes the efficiency advantages of power-of-two rings. Recent masking-based approaches~\cite{wu2024ditto, mosformer, dong2025m} significantly improve conversion efficiency by reducing modulus conversion to the wrap-bit computation as well as lightweight local modulus expansion or right-shift truncation. However, these techniques are designed for unauthenticated secret sharing and cannot preserve the authentication relation required by malicious security. Specifically, these local share transformations modify the represented secret values but cannot be homomorphically applied to the associated MACs. Directly applying these techniques therefore breaks the validity of authentication. Restoring the authentication relation requires additional MAC regeneration, which incurs substantial overhead~\cite{spdz2k} (even ignoring the security and technical issues that may arise by doing so) and largely eliminates the benefits of mixed-bitwidth computation. Therefore, efficient authenticated modulus conversion remains a fundamental missing primitive for maliciously secure mixed-bitwidth inference.

\subsection{Our Contributions}
In this paper, we fill this gap and introduce FlexShark, the privacy-preserving collaborative transformer inference framework with mixed bitwidths in the maliciously secure client-server setting. Our contributions are summarized as follows.
\begin{itemize}
\item \textbf{Efficient Authenticated Modulus Conversion.}
We propose efficient modulus conversion protocols between different power-of-two rings for authenticated secret sharing in the dishonest-majority malicious setting. By exploiting MAC-preserving primitives, we carefully decompose both modulus expansion and reduction into a single truncation operator, thereby enabling efficient mixed-bitwidth computation. Our generic construction can potentially be adapted to other MPC frameworks and security models.

\item \textbf{Operator Fusion for Mixed-Bitwidth Inference.}
Enabled by our novel modulus conversion construction, we develop a seamless operator fusion framework that integrates modulus conversion with adjacent linear and nonlinear operators. This design significantly reduces the cost of standalone modulus conversion, resulting in negligible computation and communication overhead during secure inference.

\item \textbf{Implementation and Evaluation.} 
We integrate the proposed techniques into Shark~\cite{shark} and implement FlexShark\footnote{Our code is available at \url{https://github.com/ysongzhang/FlexShark}.}, with a C++ backend and a Python frontend supporting the complete secure inference workflow and end-to-end evaluation on real-world datasets. Extensive experiments on transformer models show that FlexShark achieves up to $4.57\times$ faster preprocessing generation, $2.19\times$ reduction in preprocessing material size, $2.21\times$ faster nonlinear computation, $1.48\times$ faster end-to-end inference, and $1.29\times$ lower communication than Shark, while maintaining comparable inference accuracy. Moreover, modulus conversion accounts for only 0.7\%–3\% of Shark's inference time, while providing up to 30\% inference latency reduction.
\end{itemize}

\paragraph{Organization}
The remainder of this paper is organized as follows. Section \ref{sec:related-works} summarizes the related work. Section \ref{sec:preliminaries} introduces the basic notations and necessary background. Section \ref{sec:overview} presents the overall design of FlexShark. Section \ref{sec:conversion} describes our efficient modulus conversion protocols. Section \ref{sec:fusion} introduces the proposed operator fusion construction. Section \ref{sec:evaluation} presents the experimental evaluation. Finally, Section \ref{sec:conclusion} concludes the paper.

\section{Related Work}\label{sec:related-works}
\subsection{Secure Transformer Inference}
Early studies on secure neural network inference primarily targeted convolutional neural networks (CNNs)~\cite{mohassel2017secureml, cryptflow2, knott2021crypten, watson2022piranha, huang2022cheetah, jawalkar2024orca, mohassel2018aby3, byali2020flash, patra2020blaze, koti2021swift, dalskov2021fantastic, wagh2021falcon, koti2022tetrad, mdml24, mdsonic25}. 
The growing adoption of transformer architectures has shifted the focus of secure inference toward large language models. As illustrated in Table~\ref{tab:related}, numerous protocols have been proposed to accelerate secure inference for transformer models such as BERT and GPT2.

\begin{table*}[!htbp]
\caption{Comparison of Secure Transformer Inference Frameworks. HE: Homomorphic encryption. OT: Oblivious transfer. ASS: Additive secret sharing. FSS: Function secret sharing. No Fine-tuning or Retraining indicates that the framework is generic and easy to use, making it applicable to arbitrary model architectures. \label{tab:related}}
\centering
\begin{tabular}{cccccc}
\toprule
\multirow{2}{*}{Framework} & Cryptographic & Malicious & Dishonest & Mixed & No Fine-tuning \\
& Tools & Security & Majority & Bitwidths & or Retraining \\
\midrule
Iron~\cite{hao2022iron} & OT, ASS & $\times$ & $\checkmark$ & $\times$ & $\checkmark$ \\
CipherGPT~\cite{hou2026ciphergpt} & HE, OT, ASS & $\times$ & $\checkmark$ & $\times$ & $\checkmark$ \\
BOLT~\cite{bolt} & HE, OT, ASS & $\times$ & $\checkmark$ & $\checkmark$ & $\times$ \\
BumbleBee~\cite{bumblebee} & HE, OT, ASS & $\times$ & $\checkmark$ & $\checkmark$ & $\checkmark$ \\
NEXUS~\cite{zhang2025secure} & HE & $\times$ & $\checkmark$ & $\times$ & $\checkmark$ \\
SHAFT~\cite{shaft} & ASS & $\times$ & $\checkmark$ & $\times$ & $\checkmark$ \\
M\&M~\cite{dong2025m} & HE, OT, ASS & $\times$ & $\checkmark$ & $\checkmark$ & $\checkmark$ \\
MPCFormer~\cite{mpcformer} & ASS & $\times$ & $\checkmark$ & $\times$ & $\times$ \\
SIGMA~\cite{gupta2023sigma} & ASS, FSS & $\times$ & $\checkmark$ & $\times$ & $\checkmark$ \\
PUMA~\cite{dong2025puma} & ASS & $\times$ & $\times$ & $\times$ & $\checkmark$ \\
Ditto~\cite{wu2024ditto} & ASS & $\times$ & $\times$ & $\checkmark$ & $\times$ \\
Mosformer~\cite{mosformer} & ASS, FSS & $\checkmark$ & $\times$ & $\checkmark$ & $\checkmark$ \\
Shark~\cite{shark} & ASS, FSS & $\checkmark$ & $\checkmark$ & $\times$ & $\checkmark$ \\
\rowcolor{mygray} \textbf{FlexShark} & ASS, FSS & $\checkmark$ & $\checkmark$ & $\checkmark$ & $\checkmark$ \\
\bottomrule
\end{tabular}
\end{table*}

Most existing secure transformer inference protocols assume the semi-honest security model. In the two-party setting, Iron~\cite{hao2022iron}, CipherGPT~\cite{hou2026ciphergpt}, and BOLT~\cite{bolt} accelerate inference through lookup-table-based approximations. BumbleBee~\cite{bumblebee}, NEXUS~\cite{zhang2025secure}, and SHAFT~\cite{shaft} further improve efficiency by compressing ciphertexts or developing more efficient and accurate approximations for nonlinear functions. M\&M~\cite{dong2025m} introduces an efficient modulus conversion protocol between prime fields and power-of-two rings, significantly reducing the latency of secure transformer inference. To further improve efficiency, several frameworks employ the $(2+1)$-party model, where a trusted third party generates correlated randomness during the preprocessing phase. MPCFormer~\cite{mpcformer} adopts MPC-friendly approximations for nonlinear functions, while SIGMA~\cite{gupta2023sigma} leverages function secret sharing (FSS) to accelerate nonlinear computation. Another direction exploits the honest-majority assumption through three-party computation (3PC). PUMA~\cite{dong2025puma} and Ditto employ 2-out-of-3 replicated secret sharing to achieve substantially higher efficiency than two-party protocols.

More recently, maliciously secure transformer inference has attracted increasing attention. Mosformer~\cite{mosformer} achieves malicious security in the honest-majority three-party setting through an efficient constant-round comparison protocol, while Shark~\cite{shark} extends malicious security to the dishonest-majority two-party setting by integrating authenticated secret sharing with FSS.

\subsection{General Maliciously-Secure Computation}
Authenticated secret sharing introduced by the SPDZ protocol~\cite{DPSZ12, DKLP+13} provides a general framework for secure computation against malicious adversaries in the dishonest-majority setting. Subsequent work has substantially improved the efficiency of SPDZ preprocessing~\cite{keller2016mascot, keller2018overdrive}, making practical maliciously secure computation feasible for increasingly complex applications. Cramer et al.~\cite{spdz2k} further generalized SPDZ from finite fields to the ring $\mathbb{Z}_{2^k}$, resulting in the SPD$\mathbb{Z}_{2^k}$ protocol. 
\section{Preliminaries}\label{sec:preliminaries}
In this section, we provide the notations and the necessary background. The main notations are illustrated in Table \ref{tab:table_notations}.

\begin{table}[!htbp]
\caption{Notation table \label{tab:table_notations}}
\centering
\begin{tabular}{cc}
\toprule
Notation & Description \\
\midrule
$\lambda,\kappa$ & the computational and statistical security parameters \\
$s$ & the security parameter in SPD$\mathbb{Z}_{2^k}$~\cite{spdz2k} \\
$\mathbb{Z}_{2^n}$ & discrete ring modulo $2^n$ \\
$[l,u]$ & the interval $\{x\in\mathbb{Z} | l \leq x \leq u\}$, where $l$, $u\in\mathbb{Z}$ and $l < u$ \\
$\mathbf{1}\{p\}$ & the indicator function that equals 1 if $p$ is true and 0 otherwise \\
$a_1 \equiv_{n} a_2$ & $a_1$ and $a_2$ are congruent modulo $2^n$, i.e., $a_1 \equiv a_2 \pmod{2^n}$\\
$[x], [x]_b$ & additive secret sharing of $x \in \mathbb{Z}_{2^n}$ and the share held by $P_b$ ($b\in\{0,1\}$) \\
$[\![x]\!], [\![x]\!]_b$ & authenticated secret sharing of $x \in \mathbb{Z}_{2^n}$ and the share of $P_b$ ($b\in\{0,1\}$) \\
$\hat{x}$ & the open value called common masked value, see details in Section~\ref{subsec:fss2pc} \\
\bottomrule
\end{tabular}
\end{table}

\subsection{Basic Transformer Structure}\label{subsec:transformer}
A transformer consists of a stack of encoder and decoder blocks. Each block is composed of three major components: Multi-Head Attention (MHA), a Feed Forward Network (FFN), and Layer Normalization (LayerNorm).

MHA first computes the query ($Q$), key ($K$), and value ($V$) matrices through linear transformations. It then computes the attention as $\mathsf{Softmax}\left(QK^\top/\sqrt{d_k}\right)V,$
where $d_k$ denotes the dimension of the query/key vectors and $\mathsf{Softmax}$ normalizes the attention scores. Finally, the outputs of all attention heads are concatenated and projected through a linear transformation.

FFN is applied independently to each token and consists of two linear layers separated by a nonlinear activation function, e.g., $\mathrm{FFN}(X)=\mathsf{GELU}(XW_1+b_1)W_2+b_2,$
where $W_1$, $W_2$, $b_1$, and $b_2$ denote the weight and bias parameters.

LayerNorm normalizes the hidden representation of each token to stabilize training and inference. Given an input vector $x\in\mathbb{R}^k$, LayerNorm computes its mean
$m=\sum_i x_i/k$ and variance $v=\sum_i(x_i-m)^2/k$, and produces the normalized output $y_i=\gamma\cdot\frac{x_i-m}{\sqrt{v}}+\beta,$
where $\gamma$ and $\beta$ are learnable scaling and bias parameters.

\subsection{Security Model}\label{subsec:security}
We consider two parties $P_0$ and $P_1$, together with a malicious adversary $\mathcal{A}$ that may statically corrupt one of the parties (i.e., dishonest majority) and arbitrarily deviate from the prescribed protocol, e.g., by sending malformed or inconsistent messages, providing incorrect shares, or using incorrect randomness. Our goal is to guarantee both input privacy and output correctness against $\mathcal{A}$ in the security-with-abort setting. Following prior work~\cite{gupta2023sigma, jawalkar2024orca, shark}, we assume a trusted dealer that distributes preprocessing material to $P_0$ and $P_1$, and model it as the ideal functionality $\mathcal{F}_{\mathsf{dealer}}$. In practice, $\mathcal{F}_{\mathsf{dealer}}$ can be instantiated in several ways, including specialized secure-computation protocols executed during the preprocessing phase~\cite{spdz2k, frederiksen2015unified}, an external trusted party/service~\cite{gupta2023sigma, jawalkar2024orca, shark}, or trusted hardware.
Security is proved in the $\mathcal{F}_{\mathsf{dealer}}$-hybrid model under the universal composability (UC) framework~\cite{canetti2000security}.

\subsection{Secret Sharing Schemes}
In this work, we employ the following two secret-sharing schemes.

\subsubsection{Additive Secret Sharing}
A value $x\in\mathbb{Z}_{2^n}$ is additively shared between $P_0$ and $P_1$ if each party $P_b$ ($b\in\{0,1\}$) holds a share $[x]_b\in\mathbb{Z}_{2^n}$ such that $x\equiv_{n}[x]_0 + [x]_1$.

\subsubsection{Authenticated Secret Sharing}
To achieve malicious security in the dishonest-majority setting, our protocols employ SPD$\mathbb{Z}_{2^k}$~\cite{spdz2k}, where authenticity is enforced via information-theoretic message authentication codes (MACs)~\cite{DPSZ12, DKLP+13}. Since the ring $\mathbb{Z}_{2^n}$ contains many zero divisors, the computations are instead carried out over a larger ring modulo $\mathbb{Z}_{2^{n+s}}$, while correctness is guaranteed modulo $2^n$. Here, $s$ satisfies $s-\log s \geq \kappa$. 

We use $[\![\cdot]\!]$-sharing to denote the SPD$\mathbb{Z}_{2^k}$ authenticated secret sharing of a value $x\in\mathbb{Z}_{2^n}$. Each party $P_b$ (for $b\in\{0,1\}$) holds $[\![ x ]\!]_b=([x]_b,[t_x]_b)$, where $[x]_b,[t_x]_b\in\mathbb{Z}_{2^{n+s}}$ represent additive shares of the secret and its MAC tag, respectively. These shares satisfy $x\equiv_n[x]_0+[x]_1$ and 
\begin{align*}
    [t_x]_0+[t_x]_1\equiv_{n+s}([x]_0+[x]_1)\cdot(\Delta_0+\Delta_1),
\end{align*}
where $\Delta_b\in\mathbb{Z}_{2^s}$ is the share of the global MAC key. For a random $r$, we use $[\![r]\!]\leftarrow \mathsf{auth\text{-}share}(r)$ to denote the generation of its authenticated secret sharing. This process can be realized by the dealer functionality introduced in Section~\ref{subsec:security}.

Note that homomorphic addition of shared values, or multiplication/addition of a shared value by a public constant $c\in\mathbb{Z}_{2^n}$, can be done using local computation. For an opened value $x$, to guarantee correctness, the corresponding MAC must be checked: $[t_x]_0+[t_x]_1\equiv_{n+s}([x]_0+[x]_1)\cdot(\Delta_0+\Delta_1)$. As shown in SPD$\mathbb{Z}_{2^k}$~\cite{spdz2k}, this check can be deferred and batched with other opened values.

\subsection{Function Secret Sharing}
A two-party function secret sharing (FSS) scheme shares a function $f$ into two shares $f_0, f_1$ such that for each input $x$, $f_0(x)+f_1(x)=f(x)$. The FSS scheme consists of a key generation algorithm that produces a pair of FSS keys and an evaluation algorithm that locally evaluates the shared function using the corresponding key. There are two standard FSS primitives. A distributed point function (DPF) $f_{\alpha,\beta}^{\bullet}:\mathbb{Z}_{2^n}\rightarrow \mathbb{Z}_{2^m}$ is defined as $f_{\alpha,\beta}^{\bullet}(x)=\beta\cdot\mathbf{1}\{x=\alpha\}$, where $\alpha\in\mathbb{Z}_{2^n}$ denotes the target index and $\beta\in\mathbb{Z}_{2^m}$ is the non-zero payload. Similarly, a distributed comparison function (DCF) $f_{\alpha,\beta}^{<}:\mathbb{Z}_{2^n}\rightarrow \mathbb{Z}_{2^m}$ is defined as $f_{\alpha,\beta}^{<}(x)=\beta\cdot\mathbf{1}\{x<\alpha\}$. In Shark~\cite{shark}, the payload $\beta$ in DPF and DCF can be equipped with its MAC $\beta\cdot\Delta$, enabling authenticated secret-sharing outputs after FSS evaluation. 
\section{Design of FlexShark}\label{sec:overview}
\subsection{System Architecture}
\begin{figure}[!htbp]
    \centering
    \includegraphics[width=0.8\textwidth]{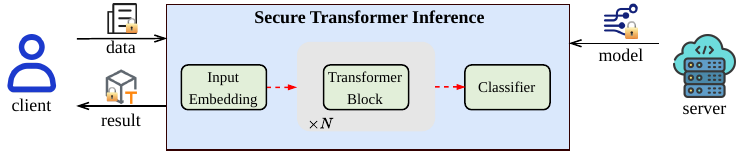}
    \caption{The system framework of FlexShark.}
    \label{fig:system}
\end{figure}

FlexShark considers privacy-preserving collaborative transformer inference in the maliciously secure client-server setting, as illustrated in Fig.~\ref{fig:system}. A server $\mathcal{S}$ owns a well-trained private transformer model and provides inference services, while a client $\mathcal{C}$ holds private input data and wishes to obtain inference results without revealing its inputs. FlexShark does not hide the architecture information of the model, such as the dimensions of weight tensors. At the beginning, $\mathcal{S}$ and $\mathcal{C}$ secret-share their respective private data. Then, they execute the secure inference protocol, and the result is reconstructed only to $\mathcal{C}$. The preprocessing phase relies on a trusted-dealer functionality, as described in Section~\ref{subsec:security}.

\begin{figure}[!htbp]
    \centering
    \includegraphics[width=0.6\textwidth]{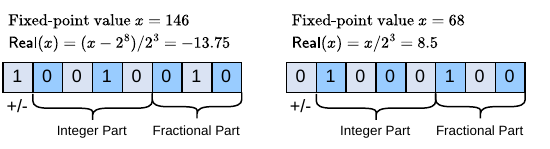}
    \caption{Examples of the fixed-point representation for signed numbers, where $n=8,f=3$.}
    \label{fig:fixed-point}
\end{figure}

Before secure inference, both the model parameters and the client inputs are encoded as fixed-point values. As illustrated in Fig.~\ref{fig:fixed-point}, the most significant bit (MSB) represents the sign bit. Non-negative values are represented by integers in the range $[0,2^{n-1}-1]$, while negative values are represented by integers in $[2^{n-1},2^n-1]$. Given a fixed-point precision $f$, a real number $v$ is encoded as
\[
\mathsf{FP}_{n,f}(v)=\lfloor v\cdot2^f\rfloor \bmod 2^n.
\]
Conversely, an element $x\in\mathbb{Z}_{2^n}$ is decoded as

\begin{align}\label{equ:real}
        \mathsf{Real}_{n,f}(x)=
        \begin{cases}
        x/2^f, & 0 \leq x < 2^{n-1} \\
        (x-2^n)/2^f, & 2^{n-1} \leq x < 2^{n}
        \end{cases}
\end{align}
By definition, the encoding and decoding functions satisfy $\mathsf{FP}_{n,f}(\mathsf{Real}_{n,f}(x))=x$.

\subsection{Secure Transformer Inference Framework with Mixed Bitwidths}
\begin{figure}[!htbp]
    \centering
    \includegraphics[width=0.7\textwidth]{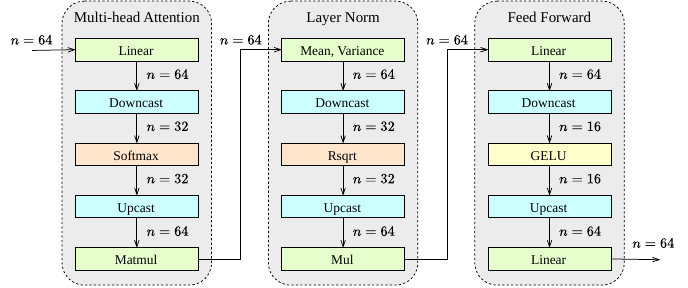}
    \caption{The mixed-bitwidth setting of FlexShark.}
    \label{fig:bitwidth}
\end{figure}

Linear operators, such as matrix multiplication, accumulate a large number of partial sums and therefore require a wider representation to avoid overflow and preserve numerical precision. In contrast, nonlinear operators mainly perform element-wise function evaluations, whose intermediate values typically lie within much smaller numerical ranges. Consequently, following the mixed-bitwidth design principle in Mosformer~\cite{mosformer}, FlexShark adopts three bitwidth configurations as shown in Fig.~\ref{fig:bitwidth}. In particular, linear operators are evaluated over a 64-bit ring with fixed-point precision $f=16$. Computationally intensive nonlinear operators, including Softmax and reciprocal square root, use a 32-bit representation with $f=12$. Activation functions such as GELU are evaluated over a 16-bit ring with $f=6$. 
These configurations are motivated by the numerical range analysis of intermediate values in transformer inference conducted in Mosformer~\cite{mosformer}, which demonstrates that all operators can safely operate under reduced bitwidths with limited impact on accuracy. We further verify the effectiveness of these configurations through our accuracy evaluation in Section~\ref{sec:evaluation}.

To support computation across three bitwidth settings, FlexShark provides two efficient and flexible modulus conversion protocols: \emph{upcast} (Section~\ref{subsec:up}), which expands secret shares to a larger ring, and \emph{downcast} (Section~\ref{subsec:down}), which reduces secret shares to a smaller ring.

\subsection{Maliciously Secure FSS-based 2PC}\label{subsec:fss2pc}
FlexShark constructs maliciously secure FSS-based 2PC protocols using circuit-dependent preprocessing~\cite{mdml24,mdsonic25}. The key idea is to mask every wire with a random preprocessing mask. Consequently, instead of operating directly on a wire value $x\in\mathbb{Z}_{2^n}$, two online parties compute on its masked representation
\[
\hat{x}=x+\tilde r \bmod 2^n,
\]
where $\hat{x}$ is an open value between two online parties (called the \textit{common masked value}) and $\tilde r\in\mathbb{Z}_{2^{n+s}}$ is sampled uniformly by the dealer during preprocessing. We briefly review the protocol below.

\noindent\textbf{Setup.} The dealer chooses uniform $\Delta_0,\Delta_1\in\mathbb{Z}_{2^s}$ and sends $\Delta_b$ to $P_b$. The dealer sets $\Delta:=\Delta_0+\Delta_1\bmod {2^{n+s}}$. 

\noindent\textbf{Input.} For an input provided by $P_b$, the dealer sends the corresponding mask $r=\tilde{r}\bmod {2^{n}}$ to $P_b$. After receiving its private input $x$, $P_b$ computes $\hat{x}=x+r \bmod {2^{n}}$ and sends $\hat{x}$ to $P_{1-b}$. As a result, both parties obtain the common masked representation of the input.

\noindent\textbf{Computation.} Given the common masked input \( \hat{x} = x + r_{\text{in}} \in \mathbb{Z}_{2^{n}} \), the gate $g_{r_{\text{in}}, \tilde{r}_{\text{out}}, \Delta} : \mathbb{Z}_{2^{n}} \to \mathbb{Z}_{2^{n+s}} \times \mathbb{Z}_{2^{n+s}}$ with input mask $r_{\text{in}} = \tilde{r}_{\text{in}} \bmod {2^{n}}$ and output mask $\tilde{r}_{\text{out}} \in \mathbb{Z}_{2^{n+s}}$ is defined as $g_{r_{\text{in}}, \tilde{r}_{\text{out}}, \Delta}(\hat{x}) = \tilde{y} \| \Delta \cdot \tilde{y}$ where $\tilde{y} = g(\hat{x} - r_{\text{in}}) + \tilde{r}_{\text{out}} \bmod {2^{n+s}}$. In the preprocessing phase, the dealer generates FSS keys $(k_0,k_1)$ corresponding to the evaluation gate. Then the dealer distributes $k_b$ and the required input/output masks to $P_b$. In the online phase, two parties use the FSS keys to evaluate the gate on input $\hat{x}$, obtaining authenticated shares of $\tilde{y}\|\Delta\cdot\tilde{y}$. Specifically, $P_0$ obtains $([\tilde{y}]_0, [t]_0)$ and $P_1$ obtains $([\tilde{y}]_1, [t]_1)$. The parties then exchange their shares of $\tilde y$ (while deferring MAC verification until the end of the protocol) and reconstruct $\hat{y}:= [\tilde{y}]_0 + [\tilde{y}]_1 \bmod {2^{n}}$. Since $\hat{y} = g(x) + r_{\text{out}}$, where $r_{\text{out}} = \tilde{r}_{\text{out}} \mod {2^{n}}$, the reconstructed value can be directly used as the common masked input of subsequent gates.

\noindent\textbf{Output.} After all gates are evaluated in topological order, the parties perform batched MAC verification and remove the output masks obtained from the dealer to recover the final results.

Shark~\cite{shark} provides a collection of FSS-based protocols for important ML operators, including matrix multiplication, ReLU, and reciprocal. In this work, we treat these protocols as hybrid functionalities and build our FlexShark on top of them.
\section{Efficient Modulus Conversions}\label{sec:conversion}
\subsection{Intuition}

Our key insight is that \emph{modulus conversion can be carefully decomposed into a sequence of MAC-preserving primitives, each of which naturally preserves the underlying MAC authentication relationship}. This observation completely avoids MAC regeneration and forms the basis of our efficient modulus conversion protocols.

$\bullet$ \underline{The first MAC-preserving primitive} is multiplication by a power of two, which is equivalent to a left shift under a larger ring. Consider an $n$-bit authenticated value $x=[x]_0+[x]_1 \bmod {2^{n}}$, where $[x]_0,[x]_1\in\mathbb{Z}_{2^{n+s}}$, together with the corresponding authenticated MAC shares $t=[t]_0+[t]_1 \bmod {2^{n+s}}$.
To expand the representation from $n$ bits to $l$ bits ($l>n$), each party $P_b$ simply multiplies both its value share and MAC share by $2^{l-n}$:
\[
[x]_b\leftarrow [x]_b\cdot2^{l-n}\pmod{{2^{l+s}}},
\qquad
[t]_b\leftarrow [t]_b\cdot2^{l-n}\pmod{{2^{l+s}}}.
\]
Since multiplication by a power of two introduces neither carries nor overflows, the underlying MAC correlation is preserved. Intuitively, this operation simply appends $l-n$ zero bits to both the value and its authentication tag. Consequently, the extra-$s$ authentication bits in the enlarged ring are preserved, allowing the shifted $l$-bit value to be authenticated without any additional computation.

$\bullet$ \underline{The second MAC-preserving primitive} is local ring reduction over power-of-two rings. Specifically, given $t=x\cdot\Delta\bmod 2^{n+s}$, the multiplicative relation is preserved after reducing the bitwidth of the modulus. For $l<n$, let $t'=t\bmod 2^{l+s}$ and $x'=x\bmod 2^{l+s}$. Then, $t'=x'\cdot\Delta\bmod 2^{l+s}$.

$\bullet$ \underline{The third MAC-preserving primitive} is truncation, which is commonly used after fixed-point multiplication to restore the original precision. Existing maliciously secure frameworks already design efficient authenticated truncation protocol $\mathrm{\Pi}_{\mathsf{Trunc}}([\![x]\!],f)$ while preserving MAC consistency \cite{mdml24, shark}. Formally, we define the truncation operation as follows.

\begin{definition}[Truncation of Represented Integers]\label{def:trunc}
    Given an element $x\in\mathbb{Z}_{2^n}$, the truncation of $x$, denoted by $\mathsf{Trunc}_n(x, f)\in\mathbb{Z}_{2^n}$, is defined as follows.
    \begin{align*}
        \mathsf{Trunc}_n(x, f)=
        \begin{cases}
        \lfloor x/2^f \rfloor, & 0 \leq x < 2^{n-1} \\
        2^n+\lfloor (x-2^n)/2^f \rfloor, & 2^{n-1} \leq x < 2^{n}
        \end{cases}
    \end{align*}
\end{definition}
In this work, we further extend the recent 1-bit-gap truncation optimization of M\&M~\cite{dong2025m} from the semi-honest setting to the malicious setting, thereby achieving lightweight authenticated truncation with only a single round of interaction and $(n+s)$ bits of communication. The details are deferred to Appendix~\ref{appendix:trunc}.

\subsection{Downcast}\label{subsec:down}
We first present our downcast protocol, which reduces both the ring size and the fixed-point precision while preserving the represented value up to the unavoidable quantization error. Given an authenticated $n$-bit value $x\in\mathbb{Z}_{2^{n}}$ with $f$-bit fixed-point precision, the protocol outputs an authenticated value $y\in\mathbb{Z}_{2^{l}}$ with $f'$-bit fixed-point precision, where $l<n$ and $f'\le f$. We assume the following \textbf{boundedness assumption}: $\mathsf{FP}_{l,f'}(\mathsf{Real}_{n,f}(x))$ does not overflow in $\mathbb{Z}_{2^l}$, i.e., $\mathsf{Real}_{n,f}(x)$ lies within the representable range of the fixed-point domain under $\mathbb{Z}_{2^l}$. Under this assumption, the downcast conversion introduces only the quantization error due to precision reduction, which is bounded by $2^{f-f'}$, corresponding to at most $2^{-f'}$ in the real-value representation.

\subsubsection{Protocol}
We present our protocol $\mathrm{\Pi}_{\mathsf{Down}}$ in Algorithm~\ref{alg:downcast}, which describes a general construction over authenticated secret sharing\footnote{Notably, the same construction can also be applied to the semi-honest setting.}. We make a novel decomposition of the downcast operation into two MAC-preserving primitives: truncation and local ring reduction, and provide a rigorous correctness proof. During preprocessing, the dealer generates a uniform mask $r\in\mathbb{Z}_{2^s}$. The online phase consists of three steps. First, it securely truncates the fractional bits to adjust the fixed-point precision while preserving the integer part. Second, the parties mask the high-order bits outside the target ring $\mathbb{Z}_{2^{l}}$ using the preprocessed uniform randomness, thereby randomizing the upper-$s$ bits. This prevents the discarded high-order bits from leaking information about the secret value. Third, each party locally discards the unnecessary high-order bits and keeps only the lowest $l+s$ bits of its authenticated share. Since all operations are MAC-preserving, the resulting authenticated value remains valid throughout the conversion.

\begin{algorithm}
\caption{Downcast ($\mathrm{\Pi}_{\mathsf{Down}}$)}
\KwIn{$[\![x]\!]$ over $\mathbb{Z}_{2^{n}}$ with $f$-bit precision.}
\KwOut{$[\![y]\!]$ over $\mathbb{Z}_{2^{l}}$ with $f^\prime$-bit precision where $l < n$, $f^\prime \leq f$.}
\textbf{Preprocessing:}
    \begin{enumerate}[label=\arabic*., align=left, leftmargin=1.2em, labelwidth=1em, labelsep=0.2em, nosep]
        \item For a $s$-bit random $r$, generate $[\![r]\!]\leftarrow\mathsf{auth\text{-}share}(r)$ over $\mathbb{Z}_{2^{n}}$. \textcolor{gray}{$\triangleright$ \scriptsize random mask}
    \end{enumerate}
\textbf{Online:}
    \begin{enumerate}[label=\arabic*., align=left, leftmargin=1.2em, labelwidth=1em, labelsep=0.2em, nosep]
        \item $[\![x^\prime]\!]\leftarrow\mathrm{\Pi}_{\mathsf{Trunc}}([\![x]\!], f-f^\prime)$. \textcolor{gray}{$\triangleright$ \scriptsize reduce fixed-point precision}
        \item $[\![z]\!]\leftarrow[\![x^\prime]\!]+2^{l}\cdot[\![r]\!]$. \textcolor{gray}{$\triangleright$ \scriptsize locally randomize high-order bits}
        \item For $b\in\{0,1\}$: \\
        $P_b$ outputs $[\![y]\!]_b:=([z]_b\bmod 2^{l+s}, [t_z]_b\bmod 2^{l+s})$. \textcolor{gray}{$\triangleright$ \scriptsize locally reduce ring size}
    \end{enumerate}
\label{alg:downcast}
\end{algorithm}

\subsubsection{FSS-based Optimization}
In our FlexShark, the implementation can be further simplified by exploiting the underlying FSS evaluation framework. Recall that the FSS-based 2PC evaluates functions over common masked input values. Let the input be masked by $r_{\mathsf{in}}\in\mathbb{Z}_{2^{n}}$ and the output by $\tilde r_{\mathsf{out}}\in\mathbb{Z}_{2^{l+s}}$.
The downcast functionality can therefore be expressed as
\begin{align}\label{equ:downcast}
    \tilde y
=
g_{\mathsf{trunc}}
(\hat x-r_{\mathsf{in}})
+
\tilde r_{\mathsf{out}}
\pmod{{2^{l+s}}},
\end{align}
where $g_{\mathsf{trunc}}:\mathbb Z_{2^{n}}
\rightarrow
\mathbb Z_{2^{n+s}}
\times
\mathbb Z_{2^{n+s}}.$

A key insight is that the masking operation in Step~2 exactly coincides with the output masking already performed by the FSS evaluation. As a result, Steps~2 and~3 need not be executed as separate protocol steps. Instead, they are naturally absorbed into the standard masked-and-open procedure of the underlying FSS protocol. Consequently, compared with the original FSS evaluation, our downcast protocol introduces no additional communication or computation beyond the truncation itself.

\subsubsection{Theoretical Analysis}
The correctness and security of the protocol are established in Lemma~\ref{lemma:downcast} and Theorem~\ref{theorem:downcast}, respectively.
For the impact of 1-bit gap truncation on correctness, we defer the discussion to Appendix~\ref{subsec:impact}.

\begin{lemma}[Correctness]\label{lemma:downcast}
    Let $x\in\mathbb{Z}_{2^n}$ with $f$-bit precision, where $l < n$ and $f^\prime \leq f$. Assume $x$ meets the boundedness assumption. After executing $\mathrm{\Pi}_{\mathsf{Down}}$, the output satisfies $|\mathsf{Real}_{l,f'}(y)-\mathsf{Real}_{n,f}(x)|< 2^{-f'}$. 
\end{lemma}
\begin{proof}
    After Step 1, we obtain $x^\prime=\mathsf{Trunc}_n(x,f-f^\prime) \bmod 2^n$. Then after Step 2, $z=x^\prime+r\cdot 2^{l} \bmod 2^n$. By the definition of $[\![\cdot]\!]$-sharing, the shares $[z]_0, [z]_1\in\mathbb{Z}_{2^{n+s}}$ satisfy $[z]_0+[z]_1\equiv_n z$. The protocol outputs $y\equiv_{l}([z]_0\bmod 2^{l+s})+([z]_1\bmod 2^{l+s})$. Therefore, 
    \begin{align*}
    y &= \Big( ([z]_0 \bmod 2^{l+s}) + ([z]_1 \bmod 2^{l+s}) \Big) \bmod 2^{l} \\
      &= ([z]_0+[z]_1) \bmod 2^{l} = z \bmod 2^{l} = x^\prime \bmod 2^{l} = \mathsf{Trunc}_n(x,f-f^\prime)\bmod 2^{l}.
    \end{align*}
    By the boundedness assumption, $\mathsf{Trunc}_n(x,f-f')$ does not overflow in the target ring $\mathbb{Z}_{2^l}$. Therefore, $x$ and $y$ have the same sign (i.e., the MSB). It suffices to consider the case where $x$ is non-negative, as the negative case follows analogously.

    According to Definition~\ref{def:trunc} and Equation~\ref{equ:real}, we have $\mathsf{Real}_{l,f'}(y)=\lfloor \frac{x}{2^{f-f'}} \rfloor/2^{f'}$ and $\mathsf{Real}_{n,f}(x)=x/2^f$. Let $x=2^{f-f'}\cdot m+E$, where $0\leq E<2^{f-f'}$. Then,
    \[
    \mathsf{Real}_{l,f'}(y)
    =
    m/2^{f'}
    =
    m\cdot 2^{f-f'}/2^f.
    \]
    Therefore,
    \[
    \left|\mathsf{Real}_{l,f'}(y)-\mathsf{Real}_{n,f}(x)\right|
    =
    \left|
    \frac{m\cdot2^{f-f'}}{2^f}
    -\frac{x}{2^f}
    \right|
    =
    \frac{|E|}{2^f}
    <
    2^{-f'} .
    \]
\end{proof}

\begin{theorem}[Security]\label{theorem:downcast}
    The protocol $\mathrm{\Pi}_{\mathsf{Down}}$ securely implements the downcast functionality against $\mathcal{A}$ in the $\mathcal{F}_{\mathsf{Trunc}}$-hybrid model.
\end{theorem}
\begin{proof}
    First, the functional correctness of the protocol is proved in Lemma~\ref{lemma:downcast}. Then, since Steps 2 and 3 involve only local operations, the protocol introduces no additional leakage beyond the truncation functionality. At the same time, because the local operations are MAC‑preserving, the MAC still holds, thereby guaranteeing robustness. Hence, in the $\mathcal{F}_{\mathsf{Trunc}}$-hybrid model, the simulation proof of our protocol is straightforward.
\end{proof}

\subsection{Upcast}\label{subsec:up}
Upcast enlarges the ring size while preserving the represented numerical value. Given an authenticated $n$-bit value $x\in\mathbb{Z}_{2^n}$ with $f$-bit fixed-point precision, the protocol outputs an authenticated value $y\in\mathbb{Z}_{2^{l}}$ with $f'$-bit precision, where $l>n$ and $l-n \geq f'-f$. The output $y$ represents the same numerical value as $x$, up to the quantization error introduced when reducing the fixed-point precision (i.e., when $f'<f$).

\subsubsection{Protocol}
Algorithm~\ref{alg:upcast} presents our protocol $\mathrm{\Pi}_{\mathsf{Up}}$ over authenticated secret sharing. Our upcast protocol follows the same design principle as downcast. Instead of introducing a dedicated ring-expansion protocol, it carefully decomposes upcast into two MAC-preserving operations: a local scaling operation followed by authenticated truncation. During the online phase, each party first locally multiplies its authenticated shares by $2^{l-n}$, thereby expanding the representation to $\mathbb{Z}_{2^{l+s}}$. It then invokes authenticated truncation with a truncation length of $l-n-f'+f$ bits, which simultaneously compensates for the preceding left shift and adjusts the fixed-point precision from $f$ to $f'$, thereby restoring the original fixed-point value.

\begin{algorithm}
\caption{Upcast ($\mathrm{\Pi}_{\mathsf{Up}}$)}
\KwIn{$[\![x]\!]$ over $\mathbb{Z}_{2^n}$ with $f$-bit precision.}
\KwOut{$[\![y]\!]$ over $\mathbb{Z}_{2^{l}}$ with $f^\prime$-bit precision where $l > n$ and $l-n \geq f'-f$.}
\textbf{Online:}
    \begin{enumerate}[label=\arabic*., align=left, leftmargin=1.2em, labelwidth=1em, labelsep=0.2em, nosep]
        \item For $b\in\{0,1\}$: \\
        Each party $P_b$ sets $[\![x^\prime]\!]_b:=([x]_b \cdot 2^{l-n} \bmod 2^{l+s}, [t_x]_b \cdot 2^{l-n} \bmod 2^{l+s})$. \textcolor{gray}{$\triangleright$ \scriptsize left shift under a larger ring}
        \item $[\![y]\!]\leftarrow\mathrm{\Pi}_{\mathsf{Trunc}}([\![x^\prime]\!], l-n-f^\prime+f)$. \textcolor{gray}{$\triangleright$ \scriptsize remove redundant scaling and adjust precision}
    \end{enumerate}
\label{alg:upcast}
\end{algorithm}

\subsubsection{FSS-based Optimization}
Similarly, under the FSS-based 2PC framework with masks $r_{\mathsf{in}}\in\mathbb{Z}_{2^n}$ and $\tilde r_{\mathsf{out}}\in\mathbb{Z}_{2^{l+s}}$, the upcast functionality can be expressed as
\begin{align}\label{equ:upcast}
\tilde y
=
g_{\mathsf{trunc}}
(2^{l-n}\cdot(\hat x-r_{\mathsf{in}}) \bmod 2^l)
+
\tilde r_{\mathsf{out}}
\pmod{2^{l+s}},
\end{align}
where $g_{\mathsf{trunc}}:\mathbb Z_{2^l}
\rightarrow
\mathbb Z_{2^{l+s}}
\times
\mathbb Z_{2^{l+s}}.$

Therefore, as in the downcast protocol, upcast can also be implemented using a single truncation evaluation.

\subsubsection{Theoretical Analysis}
The correctness and security of the protocol are established in Lemma~\ref{lemma:upcast} and Theorem~\ref{theorem:upcast}, respectively.

\begin{lemma}[Correctness]\label{lemma:upcast}
    Let $x\in\mathbb{Z}_{2^n}$ with $f$-bit precision, where $l > n$ and $l-n \geq f'-f$. After executing $\mathrm{\Pi}_{\mathsf{Up}}$, the output $y\in\mathbb{Z}_{2^{l}}$ satisfies $|\mathsf{Real}_{l,f^\prime}(y)-\mathsf{Real}_{n,f}(x)|<2^{-f'}$. 
\end{lemma}
\begin{proof}
    After Step 1, we obtain
    \begin{align*}
        x^\prime &= \big(([x]_0 \cdot 2^{l-n}) + ([x]_1 \cdot 2^{l-n})\big) \bmod 2^{l}
        =([x]_0+[x]_1)\cdot 2^{l-n} \bmod 2^{l}.
    \end{align*}
    Since $[x]_0,[x]_1\in\mathbb{Z}_{2^{n+s}}$, we can write $[x]_0+[x]_1=x+2^n\cdot c$,
    where $c$ denotes the integer represented by the most significant $s$ bits of $[x]_0+[x]_1$. Therefore,
    \begin{align*}
        x^\prime=(x+2^n\cdot c)\cdot 2^{l-n} \bmod 2^{l}=x\cdot 2^{l-n} \bmod 2^{l}
    \end{align*}
    Hence, this transformation performs a left shift by $l-n$ bits while preserving its sign bit. Specifically,
    \begin{align*}
        \begin{cases}
        0 \leq x < 2^{n-1} &\iff 0 \leq x^\prime < 2^{l-1} \\
        2^{n-1} \leq x < 2^{n} &\iff 2^{l-1} \leq x' < 2^{l}
        \end{cases}
    \end{align*}
    
    -- First, we consider the case $f'\geq f$. According to Definition~\ref{def:trunc} and $l-n-f'+f\geq 0$, Step 2 outputs
    \begin{align*}
        y &= \mathsf{Trunc}_{l}(x', l-n-f^\prime+f)
        =
        \begin{cases}
        \lfloor x'/2^{l-n-f^\prime+f} \rfloor, & 0 \leq x' < 2^{l-1} \\
        2^{l}+\lfloor (x'-2^{l})/2^{l-n-f^\prime+f} \rfloor, & 2^{l-1} \leq x' < 2^{l}
        \end{cases}
    \end{align*}
    Since $f'-f\geq 0$, we have
    \begin{align*}
        \lfloor x'/2^{l-n-f^\prime+f} \rfloor=\lfloor x\cdot 2^{l-n}/2^{l-n-f^\prime+f} \rfloor=x\cdot 2^{f^\prime-f},
    \end{align*}
    and
    \begin{align*}
        2^{l}+\lfloor \frac{x'-2^{l}}{2^{l-n-f^\prime+f}} \rfloor 
        & = 2^{l}+\lfloor x\cdot 2^{f^\prime-f}-2^{n+f^\prime-f} \rfloor
        = 2^{l}+(x-2^n)\cdot 2^{f^\prime-f}.
    \end{align*}
    Since $y$ and $x'$ have the same sign (i.e., the MSB) and according to Equation~\ref{equ:real}, we have $\mathsf{Real}_{l,f'}(y)=\mathsf{Real}_{n,f}(x)$.
    
    -- Second, we consider the case $f'<f$. The conversion procedure can be directly decomposed into two steps: an exact upcast from $(n,f)$ to $(l,f)$, followed by a truncation that reduces the precision from $f$ to $f'$. Let $z$ denote the intermediate value after the exact upcast. From the above analysis, we have $\mathsf{Real}_{l,f}(z)=\mathsf{Real}_{n,f}(x)$. Then, after truncation, according to Definition~\ref{def:trunc}, $|\mathsf{Real}_{l,f'}(y)-\mathsf{Real}_{l,f}(z)|<2^{-f'}$. Combining the above equations yields $|\mathsf{Real}_{l,f'}(y)-\mathsf{Real}_{n,f}(x)|<2^{-f'}$.
\end{proof}

\begin{theorem}[Security]\label{theorem:upcast}
    The protocol $\mathrm{\Pi}_{\mathsf{Up}}$ securely implements the upcast functionality against $\mathcal{A}$ in the $\mathcal{F}_{\mathsf{Trunc}}$-hybrid model.
\end{theorem}
\begin{proof}
    Since Step 1 involves only local operations and the functional correctness of the protocol is proved in Lemma~\ref{lemma:upcast}, the security of our protocol directly follows from that of the underlying truncation protocols in the $\mathcal{F}_{\mathsf{Trunc}}$-hybrid model.
\end{proof}

\section{Operator Fusion}\label{sec:fusion}
Equations~\ref{equ:downcast} and~\ref{equ:upcast} show that both downcast and upcast can ultimately be reduced to truncation. This novel construction enables a key system-level optimization in FlexShark, namely operator fusion, which is not supported by prior conversion methods. The core observation is that \emph{truncation is already pervasive throughout transformer inference}, serving as an essential operation for maintaining fixed-point precision after arithmetic computations. Thus, modulus conversion can be transparently fused into existing computations by simply \emph{adjusting the truncation length}, rather than introducing dedicated conversion protocols. Consequently, modulus conversion incurs almost free communication and computation across the entire inference pipeline.

\subsection{Linear Computation with Downcast}
\begin{figure}[!htbp]
    \centering
    \includegraphics[width=0.5\textwidth]{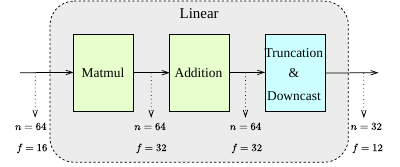}
    \caption{The operator fusion between the linear layer and downcast.}
    \label{fig:linear}
\end{figure}

As illustrated in Fig.~\ref{fig:bitwidth}, each linear layer in multi-head attention and the feed-forward network consists of a matrix multiplication, a truncation to restore the precision, and a bias addition. Since the bias is a model parameter held by the server, the server can encode it with $2f$-bit fixed-point precision during the input phase. Therefore, the truncation can be postponed until after the bias addition without affecting the computation result. This property enables the downcast operation to be fused with the existing truncation in the linear layer, as illustrated in Fig.~\ref{fig:linear}. Instead of performing two successive truncations with precisions $f$ and $f-f'$, FlexShark performs a single truncation with precision $2f-f'$. As a result, downcast is completely absorbed into the original computation without introducing any extra overhead.

A similar optimization applies to the LayerNorm operation. Recall that LayerNorm first computes the variance $\frac{1}{k}\sum_{i=0}^{k-1}(x[i]-m)^2$ before evaluating the Reciprocal Square Root (\textsf{Rsqrt}), where $k$ is the public vector dimension and $m$ is the mean. Since the scaling factor $\frac{1}{k}$ is a public fixed-point constant, the multiplication is naturally followed by a truncation to restore the precision. Instead of inserting an additional downcast before \textsf{Rsqrt} in Fig.~\ref{fig:bitwidth}, FlexShark simply adjusts the precision of this existing truncation. Consequently, the required downcast is entirely hidden inside the variance computation without introducing any additional cost.

\subsection{Nonlinear Computation with Upcast}
FlexShark evaluates nonlinear functions, including the exponential function, reciprocal, reciprocal square root, and softmax, using the lookup-table-based protocols proposed in Mosformer~\cite{mosformer}. Each of these protocols ends with a fixed-point multiplication followed by a truncation. Therefore, the required upcast can be seamlessly fused into this existing truncation by adjusting its precision (i.e., directly upcasting from $(n,2f)$ to $(l,f')$), eliminating the need for a separate modulus conversion step.
The only exception is \textsf{GELU}, whose computation pipeline does not contain a suitable truncation operation and therefore requires a standalone upcast.

\begin{figure}[!htbp]
    \centering
    \includegraphics[width=0.8\textwidth]{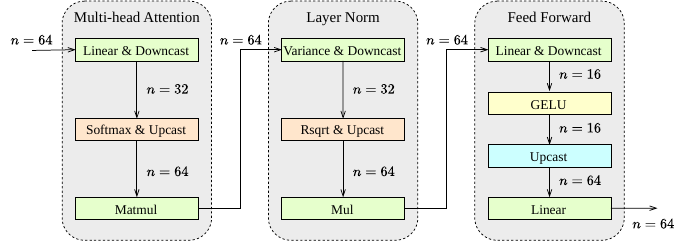}
    \caption{The operator fusion framework of FlexShark.}
    \label{fig:fusion}
\end{figure}

Overall, after applying the operation fusion strategy, the standalone modulus conversion is required only after the \textsf{GELU} operation, as shown in Fig.~\ref{fig:fusion}. As a result, the total number of required modulus conversions equals the number of transformer layers.

\section{Evaluation}\label{sec:evaluation}
We implement both the preprocessing and online phases of FlexShark on top of Shark~\cite{shark} in C++, and develop a Python frontend that integrates model preparation, fixed-point encoding, secure inference, and prediction evaluation, enabling end-to-end evaluation over real-world datasets. 

\noindent\textbf{Environment.}
All experiments are conducted on a server running Ubuntu 22.04 equipped with an Intel Xeon Gold 6348 CPU and 1 TB of RAM. We consider two network settings: (1) a LAN with 10 Gbps bandwidth and 0.1 ms round-trip latency, and (2) a WAN with 400 Mbps bandwidth and 100 ms round-trip latency, emulated using the \texttt{tc} command. 

\noindent\textbf{Baselines.}
We compare FlexShark against two state-of-the-art maliciously secure transformer inference frameworks listed in Table~\ref{tab:related}: (1) Shark~\cite{shark}, an FSS-based 2PC framework, and (2) Mosformer~\cite{mosformer}, an honest-majority 3PC framework\footnote{Since Mosformer's preprocessing implementation is not publicly available, we evaluate only its online phase.}. For a fair comparison, we re-run Shark and Mosformer in our environment, and both the baselines and our framework use 16 threads per party to parallelize computations.

\noindent\textbf{Concrete Parameters.}
We set the security parameter $s=64$, $\kappa=40$, and $\lambda=126$. The setting for fixed-point numbers is illustrated in Fig.~\ref{fig:bitwidth}.

\noindent\textbf{Models \& Datasets.}
We evaluate FlexShark on BERT-base~\cite{bert}, the de facto benchmark for secure transformer inference, across three GLUE benchmark tasks: QNLI, RTE, and STS-B. QNLI and RTE are classification tasks, whose performance is measured by prediction accuracy. STS-B is a semantic textual similarity regression task, where performance is measured via Pearson and Spearman correlation coefficients. We also evaluate FlexShark on GPT2-base~\cite{gpt2} over the WikiText-103 dataset, with perplexity used as the evaluation metric.

\subsection{Overall Performance}

\subsubsection{Preprocessing Phase}
Table~\ref{tab:prep} summarizes the preprocessing cost of FlexShark. During preprocessing, the dealer locally generates the FSS materials and distributes them to the server and the client. Therefore, the computation time corresponds to the dealer's local FSS generation time.

Compared with Shark, FlexShark reduces the preprocessing computation time by up to 4.57$\times$ while decreasing the total preprocessing material size by up to 2.19$\times$. These improvements are enabled by our efficient modulus conversion protocol, which performs nonlinear computation using reduced bitwidths instead of Shark's uniform 64-bit representation. Since both the computational complexity and the key size of FSS scale linearly with the input bitwidth, reducing the modulus substantially lowers the cost of FSS generation and the size of the generated materials. The results demonstrate that FlexShark significantly reduces the offline overhead without sacrificing malicious security.

\begin{table}[!htbp]
\caption{The computation time and the size of preprocessing materials in the preprocessing phase. \label{tab:prep}}
\centering
\setlength{\tabcolsep}{2pt}
\begin{tabular}{ccccccccc}
\toprule
\multirow{3}{*}{Protocol} & \multicolumn{4}{c}{BERT-base (128 input tokens)} & \multicolumn{4}{c}{GPT2-base (64 input tokens)} \\
\cmidrule(r){2-5}
\cmidrule(r){6-9}
& Time & \multicolumn{3}{c}{Size (GB)} & Time & \multicolumn{3}{c}{Size (GB)} \\
\cmidrule(r){3-5}
\cmidrule(r){7-9}
& (Seconds) & Server & Client & Total & (Seconds) & Server & Client & Total \\
\midrule
Shark & 284.97 & 40.72 & 40.08 & 80.80 & 117.86 & 19.42 & 18.78 & 38.20 \\
FlexShark  & 62.32 & 18.77 & 18.14 & 36.91 & 33.24 & 9.38 & 8.74 & 18.12 \\
Improvement  & \textbf{4.57$\times$} & \textbf{2.17$\times$} &
\textbf{2.21$\times$} & \textbf{2.19$\times$} & \textbf{3.55$\times$} & \textbf{2.07$\times$} &
\textbf{2.15$\times$} & \textbf{2.11$\times$}  \\
\bottomrule
\end{tabular}
\end{table}

\subsubsection{Online Phase}
Table~\ref{tab:online} reports the online latency and communication cost under both LAN and WAN settings.
Compared with Shark, FlexShark achieves 1.49$\times$-2.21$\times$ speedup on nonlinear computation while introducing almost no overhead for linear layers. Consequently, the end-to-end inference latency is reduced by 1.42$\times$-1.48$\times$ in LAN and 1.23$\times$-1.30$\times$ in WAN. Meanwhile, FlexShark reduces the communication cost of nonlinear computation by 1.78$\times$-1.93$\times$, resulting in an overall communication reduction of 1.26$\times$-1.29$\times$.
These improvements arise from our non-uniform bitwidth design. In particular, FlexShark preserves the 64-bit representation only for linear layers to maintain numerical precision, while executing nonlinear operations over 32-bit or 16-bit rings through efficient modulus conversion. Since nonlinear functions dominate the inference cost, reducing their bitwidth substantially decreases both runtime latency and communication, while leaving the performance of linear layers nearly unchanged.

Compared with Mosformer, FlexShark is 1.76$\times$-1.97$\times$ faster in LAN, 2.93$\times$-3.64$\times$ faster in WAN, and achieves 3.74$\times$-5.21$\times$ lower communication cost. This demonstrates that the FSS-based 2PC design remains highly competitive even against an honest-majority 3PC framework.

\begin{table}[!htbp]
\caption{The online time and communication costs in WAN and LAN settings. Communication cost is reported per party.}
\label{tab:online}
\centering
\setlength{\tabcolsep}{2pt}
\begin{tabular}{ccccc}
\toprule
\multirow{3}{*}{Protocol} & \multicolumn{4}{c}{LAN Time (seconds)} \\
\cmidrule(r){2-5}
& \multicolumn{2}{c}{BERT-base (128 input tokens)} & \multicolumn{2}{c}{GPT2-base (64 input tokens)} \\
\cmidrule(r){2-3}
\cmidrule(r){4-5}
& Nonlinear & Total & Nonlinear & Total \\
\midrule
Mosformer & -- & 48.72 (\textbf{1.76$\times$}) & -- & 29.58 (\textbf{1.97$\times$}) \\
Shark & 25.15 (\textbf{1.86$\times$}) & 39.23 (\textbf{1.42$\times$}) & 13.58 (\textbf{2.21$\times$}) & 22.21 (\textbf{1.48$\times$}) \\
FlexShark & 13.49 (1.00$\times$) & 27.64 (1.00$\times$) & 6.15 (1.00$\times$) & 15.02 (1.00$\times$) \\
\bottomrule
\multirow{3}{*}{Protocol} & \multicolumn{4}{c}{WAN Time (seconds)} \\
\cmidrule(r){2-5}
& \multicolumn{2}{c}{BERT-base (128 input tokens)} & \multicolumn{2}{c}{GPT2-base (64 input tokens)} \\
\cmidrule(r){2-3}
\cmidrule(r){4-5}
& Nonlinear & Total & Nonlinear & Total \\
\midrule
Mosformer & -- & 353.88 (\textbf{2.93$\times$}) & -- & 283.97 (\textbf{3.64$\times$}) \\
Shark & 99.98 (\textbf{1.92$\times$}) & 157.02 (\textbf{1.30$\times$}) & 61.41 (\textbf{1.49$\times$}) & 96.12 (\textbf{1.23$\times$}) \\
FlexShark & 51.96 (1.00$\times$) & 120.80 (1.00$\times$) & 41.23 (1.00$\times$) & 78.08 (1.00$\times$) \\
\bottomrule
\multirow{3}{*}{Protocol} & \multicolumn{4}{c}{Communication (GB)} \\
\cmidrule(r){2-5}
& \multicolumn{2}{c}{BERT-base (128 input tokens)} & \multicolumn{2}{c}{GPT2-base (64 input tokens)} \\
\cmidrule(r){2-3}
\cmidrule(r){4-5}
& Nonlinear & Total & Nonlinear & Total \\
\midrule
Mosformer & -- & 4.19 (\textbf{3.74$\times$}) & -- & 2.45 (\textbf{5.21$\times$}) \\
Shark & 0.80 (\textbf{1.78$\times$}) & 1.44 (\textbf{1.29$\times$}) & 0.29 (\textbf{1.93$\times$}) & 0.59 (\textbf{1.26$\times$}) \\
FlexShark & 0.45 (1.00$\times$) & 1.12 (1.00$\times$) & 0.15 (1.00$\times$) & 0.47 (1.00$\times$) \\
\bottomrule
\end{tabular}
\end{table}

\begin{figure}[!htbp]
    \centering
    \includegraphics[width=0.75\textwidth]{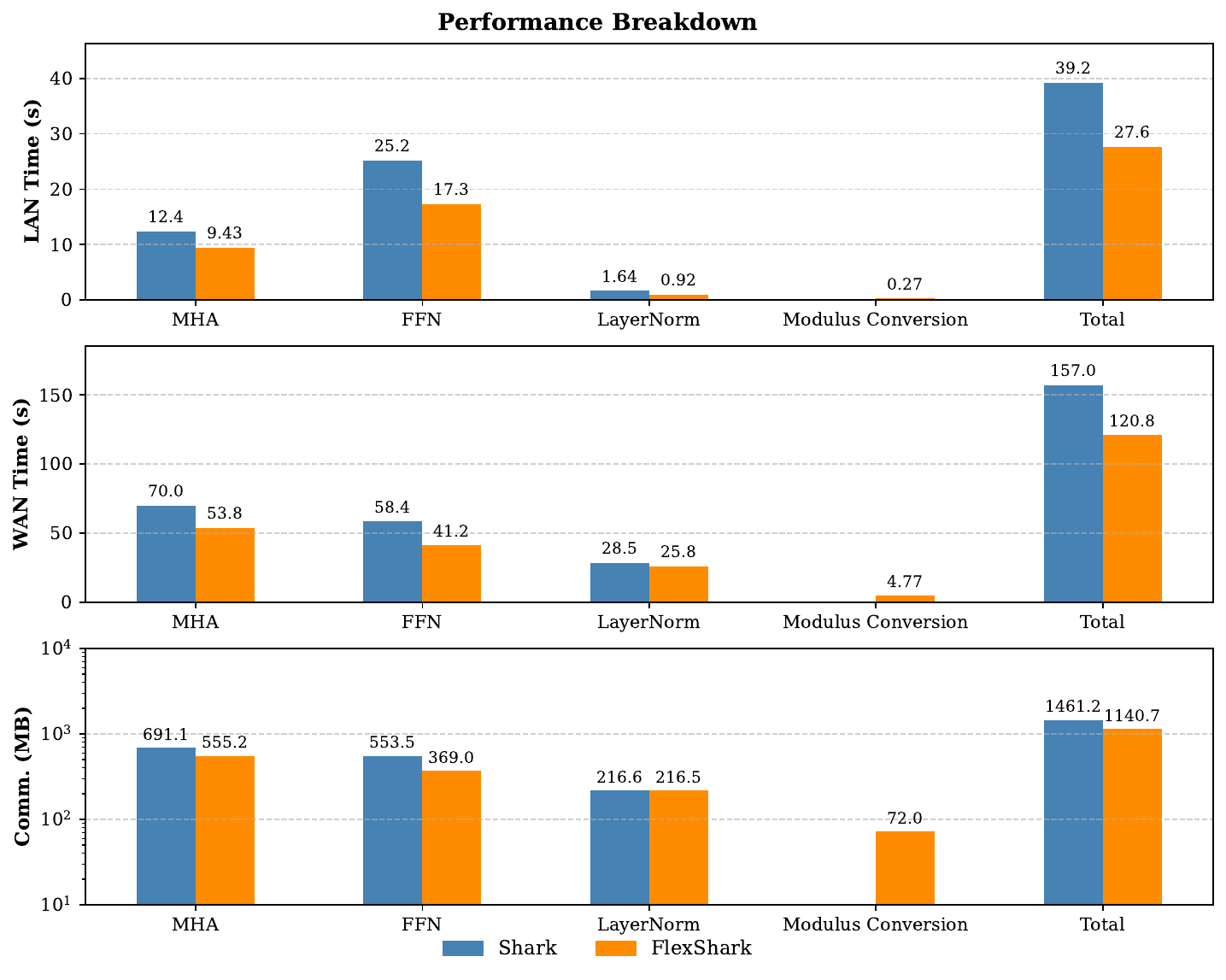}
    \caption{Online performance comparison and breakdown of secure BERT-base inference with 128 input tokens.}
    \label{fig:breakdown}
\end{figure}

\subsection{Breakdown Performance}
The online performance breakdown is shown in Fig.~\ref{fig:breakdown}. In FlexShark, modulus conversion accounts for only 1\% of the total runtime in LAN, 4\% in WAN, and 6\% of the total communication cost. Relative to the total cost of Shark, these overheads correspond to only 0.7\% of the runtime in LAN, 3\% in WAN, and 5\% of the communication cost.

Despite this negligible additional cost, modulus conversion enables substantially more efficient nonlinear computation, leading to an overall reduction of 30\% in LAN latency, 23\% in WAN latency, and 22\% in total communication. These results show that a small modulus conversion overhead yields substantial reductions in both latency and communication, making it a highly cost-effective optimization.

\subsection{Accuracy}
To demonstrate the effectiveness of our framework and evaluate the numerical impact of reduced-bitwidth nonlinear computation, we conduct private inference for the BERT-base and GPT2-base models on four datasets. For QNLI and STS-B, to ensure reproducibility, we select the first 1,000 validation examples as a deterministic evaluation subset. For RTE, we use the full validation set of 277 examples. For WikiText-103, we first concatenate all non-empty validation lines, tokenize the resulting text with the GPT-2 tokenizer, and then extract the first 50 non-overlapping segments of length 64 tokens as evaluation inputs.

Table~\ref{tab:acc} reports the prediction accuracy. Compared with plaintext inference, FlexShark incurs at most a 2.06\% accuracy drop, with an average degradation of only 1.62\%. Furthermore, compared with Shark, the additional accuracy loss is within 1\% across all datasets. These results indicate that executing nonlinear operations with reduced bitwidths preserves model accuracy while enabling substantial improvements in preprocessing efficiency and online inference performance.

\begin{table}[!htbp]
\caption{Accuracy of BERT on the GLUE benchmark and GPT2 on the WikiText-103 dataset. The values in parentheses represent the accuracy drop compared with plaintext inference. For the WikiText-103 metric, a lower score indicates better performance.}
\label{tab:acc}
\centering
\setlength{\tabcolsep}{8pt}
\begin{tabular}{lcccc}
\toprule
Dataset & Size & Plaintext\textsuperscript{\textdagger} & Shark & FlexShark \\
\midrule
QNLI  & 1000 & 91.76\% & 90.70\% (1.06\%$\downarrow$) & 89.70\% (2.06\%$\downarrow$) \\
RTE   & 277  & 71.12\% & 69.68\% (1.44\%$\downarrow$) & 69.31\% (1.81\%$\downarrow$) \\
STS-B & 1000 & 88.75\% & 88.38\% (0.37\%$\downarrow$) & 87.76\% (0.99\%$\downarrow$) \\
Average & -- & -- & 0.96\%$\downarrow$ & 1.62\%$\downarrow$ \\
\midrule
WikiText-103 & 50 & 76.44 & 76.55 (0.11$\downarrow$) & 76.98 (0.54$\downarrow$)\\
\bottomrule
\end{tabular}
\begin{tablenotes}
\footnotesize
\item \textsuperscript{\textdagger}For each GLUE task, we report the
higher of the plaintext scores obtained on the full evaluation
set and the selected subset, as plaintext inference occasionally
underperforms encrypted inference on the latter.
\end{tablenotes}
\end{table}
\section{Conclusion}\label{sec:conclusion}

In this paper, we propose a secure mixed-bitwidth transformer inference framework, FlexShark, with almost free modulus conversion in a maliciously secure client-server setting. FlexShark enables a privacy-preserving collaborative transformer inference system with low end-to-end latency and communication cost. Experimental results demonstrate that FlexShark outperforms the state-of-the-art maliciously secure transformer inference solutions in both communication and time. Future work could explore migrating our constructions to other MPC frameworks and security models.

\begin{subappendices}
\renewcommand{\thesection}{\arabic{section}}

\section{Truncation with 1-bit Gap}\label{appendix:trunc}
\subsection{Protocol}\label{subsec:trunc}
We extend the semi-honest truncation protocol in M\&M~\cite{dong2025m} to support the malicious setting. Specifically, given a $n$-bit secret-shared value $[\![x]\!]$, $\mathrm{\Pi}_{\mathsf{Trunc}}$ returns $[\![x^\prime]\!]$, where $x^\prime=\mathsf{ARS}_{n,f}(x)$. Here, $\mathsf{ARS}$ denotes the arithmetic right shift. We assume $x\in[-2^{n-2},2^{n-2})$ \cite{LXY24, dong2025m} and define $y=x+2^{n-2}\in[0,2^{n-1})$, which implies $\mathsf{MSB}(y)\equiv 0$. Consequently, $\mathsf{ARS}_{n,f}(x)=\mathsf{LRS}_{n,f}(y)-2^{n-f-2}$, where $\mathsf{LRS}$ denotes the logical right shift. Recall that $x=\hat{x}-r_x$. Hence, $y=\hat{x}-r_x+2^{n-2}=\hat{y}-r_x$, where $\hat{y}=\hat{x}+2^{n-2}$ is public. It follows that $\mathsf{LRS}_{n,f}(y)=\mathsf{LRS}_{n,f}(\hat{y})-\mathsf{LRS}_{n,f}(r_x)+2^{n-f}\cdot\mathbf{1}\{\hat{y}<r_x\}-\mathbf{1}\{\hat{y}\bmod 2^f < r_x \bmod 2^f\}$. Since $\mathsf{MSB}(y)=0$, we can exploit this to efficiently compute the carry indicator $\mathbf{1}\{\hat{y}<r_x\}$. Specifically, 
\begin{itemize}
    \item If $\mathsf{MSB}(\hat{y})=0$ and $\mathsf{MSB}(r_x)=1$, then $\mathbf{1}\{\hat{y}<r_x\}$ must be equal to 1.
    \item Otherwise, $\mathbf{1}\{\hat{y}<r_x\}$ must be equal to 0.
\end{itemize}
This implies that $\mathbf{1}\{\hat{y}<r_x\}=(1-\mathsf{MSB}(\hat{y}))\cdot\mathsf{MSB}(r_x)$. As for the term $\mathbf{1}\{\hat{y}\bmod 2^f < r_x \bmod 2^f\}$, we omit it since it introduces only a 1-bit error. Note that, since $r_x$ is a preprocessing randomness, the authenticated shares of $[\![\mathsf{LRS}_{n,f}(r_x)]\!]$ and $[\![\mathsf{MSB}(r_x)]\!]$ can be generated by the dealer. Therefore, the parties can locally compute the authenticated share $[\![x']\!]=\mathsf{LRS}_{n,f}(\hat{y})-[\![\mathsf{LRS}_{n,f}(r_x)]\!]+2^{n-f}\cdot(1-\mathsf{MSB}(\hat{y}))\cdot[\![\mathsf{MSB}(r_x)]\!]-2^{n-f-2}$, as $\hat{y}$ is publicly known to both parties. Consequently, when instantiated in FSS-based 2PC, our truncation protocol requires only a single opening operation.

\subsection{Correctness Discussion of Modulus Conversion}\label{subsec:impact}
According to the protocol description in Appendix~\ref{subsec:trunc}, we have
\[
\mathsf{Trunc}_n^{\mathsf{1\text{-}bit}}(x, f)=\mathsf{Trunc}_n(x, f)+e,
\]
where $e\in\{0,1\}$. The additional 1-bit error in the integer representation corresponds to a real-value error of $2^{-f'}$, where $f'$ denotes the fixed-point precision after truncation. Therefore, the 1-bit gap truncation introduces at most an additional $2^{-f'}$ error to Theorems \ref{theorem:downcast} and \ref{theorem:upcast}. 

Taking downcast as an example, we have $y=\mathsf{Trunc}_n^{\mathsf{1\text{-}bit}}(x, f-f')\bmod 2^l.$
Then, $\mathsf{Real}_{l,f'}(y)=(m+e)/2^{f'}=(m+e)\cdot 2^{f-f'}/2^f.$
Consequently,
\[
\left|\mathsf{Real}_{l,f'}(y)-\mathsf{Real}_{n,f}(x)\right|=
    \left|
    \frac{(m+e)\cdot2^{f-f'}}{2^f}
    -\frac{x}{2^f}
    \right|
    =
    \frac{|e\cdot2^{f-f'}-E|}{2^f}
    <
    2^{-f'+1},
\]
where $0\leq E<2^{f-f'}$. The analysis for upcast can be derived analogously, yielding the same error bound.

\section{Discussion of Truncation Error Accumulation}
The truncation error is at most $2^{-f}$ in the real-valued representation, with its occurrence probability determined by the fractional part of $x$. Although such errors may accumulate across multiple truncation operations, their magnitude remains explicitly bounded and is controlled by the chosen fractional precision. In our setting, the selected fractional precision makes the per-truncation error sufficiently small, and our end-to-end experiments confirm that the resulting numerical error has negligible impact on model accuracy.

\end{subappendices}

\bibliographystyle{splncs04}
\bibliography{Ref}

\end{document}